%% file: main.tex
\documentclass{article}
\usepackage{iclr2027_conference,times}

\input{math_commands.tex}

\usepackage{amsmath}
\usepackage{amssymb}
\usepackage{booktabs}
\usepackage{graphicx}
\usepackage{wrapfig}
\usepackage{placeins}
\usepackage{hyperref}
\usepackage{url}


\title{Model as Inference Advisor: Leveraging LLM Semantics for Agentic KV Cache Scheduling}

\hypersetup{hidelinks,pdfauthor={Zewen Huang, Xiangwen Zhuge, Yingkun Hu, Zheng Yang, Yunhao Liu},pdftitle={Model as Inference Advisor: Leveraging LLM Semantics for Agentic KV Cache Scheduling}}
\author{Zewen Huang\textsuperscript{1}, Xiangwen Zhuge\textsuperscript{1}, Yingkun Hu\textsuperscript{1}, Zheng Yang\textsuperscript{1}, Yunhao Liu\textsuperscript{1}\\
\normalfont\textsuperscript{1}Tsinghua University, China}

\iclrfinalcopy

\begin{document}

\maketitle
\lhead{Preprint}

\begin{abstract}
Agentic workloads powered by Large Language Models (LLMs) are becoming increasingly critical; however, their long contexts and concurrent executions generate massive key-value (KV) caches, imposing severe GPU memory pressure. To alleviate this bottleneck, hierarchical KV cache offloading and scheduling are imperative. Existing scheduling policies typically rely on request histories or agent importance, without fully distinguishing task-specific return behavior within the same tool. This semantic ambiguity can cause scheduling mismatches that underutilize hierarchical storage resources and degrade response latency. To bridge this gap, we propose \textbf{Model as Inference Advisor (MIA)}, a novel inference system that leverages the LLM itself to expose performance-relevant task semantics as structured hints, enabling highly efficient hierarchical cache management. Experiments on Terminal-Bench demonstrate that MIA reduces mean time to first token (TTFT) and mean job completion time (JCT) by up to 28.7\% and 9.1\%, respectively, relative to the vLLM baseline.
\end{abstract}

\section{Introduction}

Agentic workloads are becoming an important target for optimizing large language model (LLM) inference systems~\citep{316108,zhu2026tracelabcharacterizingcodingagent,kang2026thunderagentsimplefastprogramaware}. As agents alternate between model inference and tool execution, each tool result extends the conversation, so successive requests share an increasingly long prefix. Reusing the key-value (KV) cache for this prefix avoids repeated prefill and reduces time to first token (TTFT). Preserving this benefit across requests, however, requires keeping the cache available while the session waits for shell commands, retrieval, compilation, or tests. In high-concurrency settings, numerous idle sessions accumulate massive reusable KV caches, even when not actively decoding. This immense demand for GPU high-bandwidth memory (HBM) renders KV cache capacity a primary bottleneck in agentic serving.

Hierarchical KV caching is an important way to accommodate these caches beyond limited HBM, placing inactive caches in host memory or SSD and restoring them on demand~\citep{gao2024costefficientlargelanguagemodel,qin2025mooncakekvcachecentricdisaggregatedarchitecture,liu2025lmcacheefficientkvcache,318383}. This capacity extension introduces two coupled scheduling decisions: offloading moves inactive caches out of HBM to free space, while prefetching restores them before reuse to hide transfer latency.

Figure~\ref{fig:kv-scheduling-problem}(a) illustrates how incoming requests and predicted returns trigger cache rotation between HBM and RAM across competing sessions. The timing of both movements matters (Figure~\ref{fig:kv-scheduling-problem}(b,c)): offloading too early exposes restoration latency on a cold return, whereas offloading too late delays HBM reclamation. Prefetching too early occupies memory needed by other sessions; prefetching too late leaves transfer on the critical path. Thus, hierarchical caching requires coordinating which caches move and when, rather than managing each request in isolation. Baseline runtimes make these decisions from local state (Figure~\ref{fig:advisor-comparison}(a)).

Exploration of offloading and prefetching policies for agentic serving is still limited. Some studies estimate reuse from request histories, tool identities, observed durations, and workflow structure to set cache residency or choose victims~\citep{li2026continuumefficientrobustmultiturn,pan2025kvflowefficientprefixcaching,zheng2026efficientservingdynamicagent}, as shown in Figure~\ref{fig:advisor-comparison}(b). These signals are useful but semantically ambiguous. The same bash tool can execute a status query, a selected test, a repository-wide build, or a background launch, each with different return behavior. This ambiguity can lead to inaccurate return-time estimates: offloading too early or prefetching too late exposes restoration latency, whereas offloading too late or prefetching too early occupies HBM needed by other sessions. Another approach exposes application-level interfaces~\citep{biswas2026sutradharaintelligentorchestratorenginecodesign,gim2025pieprogrammableservingemerging}, through which applications directly manage KV caches or pass agent orchestration information to the inference engine (Figure~\ref{fig:advisor-comparison}(c)). These interfaces require workload-specific adaptation, increasing development effort for agent developers while still leaving task-specific semantics difficult to obtain.

We therefore seek a more accurate, low-cost approach to KV-cache management through automated use of task semantics. Inspired by the model's role in controlling the agent harness, we let its understanding of the current operation, scope, and execution mode inform the inference scheduler. As models are not well suited to predicting exact completion times or directly issuing physical scheduling commands, we consider it more appropriate to use model-generated semantics to assist runtime decisions. We term this approach \textbf{Model as Inference Advisor (MIA)} (Figure~\ref{fig:advisor-comparison}(d)): the model provides structured semantic hints, while the runtime retains cache control, calibrating these hints against observed behavior to finalize offloading and prefetching decisions.

Realizing MIA requires addressing three challenges. First, free-form model outputs can be inaccurate and ambiguous, failing to express performance characteristics in a form useful to the inference system. Second, a gap separates semantic estimates from feasible scheduling policies, whose effectiveness depends on infrastructure performance and workload conditions. Third, sessions cannot be scheduled in isolation: live memory pressure, transfer costs, and competing sessions all affect whether a cache movement is beneficial.

MIA addresses these challenges through a model-side Hint protocol and an inference-side scheduling backend. The model emits a grammar-constrained, structured Hint describing performance-relevant facets such as operation, scope, execution mode, and a coarse completion window, without naming cache blocks or prescribing physical actions. The backend fuses this Hint with tool statistics and online calibration to estimate return behavior, then evaluates that estimate together with live cache costs to guide both offloading and prefetching. A two-plane design separates semantic advice from runtime decision making: the advice plane produces and calibrates scheduling evidence, while the decision plane validates current resource state and executes stable actions. Missing or invalid Hints naturally fall back to statistical or native policies.

\input{figures/fig1_kv_scheduling.tex}

\input{figures/fig2_advisor_comparison.tex}

We make the following contributions:
\begin{itemize}
  \item We introduce MIA, a novel inference system that conveys task-specific semantics to the inference runtime, expanding the information available to the inference engine for KV-cache scheduling.
  \item We design a structured Hint protocol and a semantics-aware scheduling backend that convert semantic information into calibrated return-time distributions, enabling better-informed KV-cache offloading and prefetching decisions.
  \item We implement MIA on vLLM and evaluate it using agentic workload traces. On Terminal-Bench, MIA reduces mean TTFT and mean JCT by up to 28.7\% and 9.1\%, respectively, relative to the vLLM baseline, with auxiliary inference cost included.
\end{itemize}

\section{Background}

\subsection{Agentic Workloads}

Agentic workloads repeatedly alternate between LLM inference and tool execution within a persistent session~\citep{316108,zhu2026tracelabcharacterizingcodingagent,kang2026thunderagentsimplefastprogramaware}. Each return from a tool adds observations to the conversation, so subsequent requests reuse an increasingly long prefix. KV caching avoids recomputing that prefix, but the state must remain available across requests rather than only during decoding. As context length and session concurrency grow, the amount of reusable KV state can exceed GPU high-bandwidth memory (HBM), making cache capacity a central concern for agentic serving.

Tool execution creates intervals in which a session is inactive on the GPU but its cache remains useful. Keeping every waiting session in HBM wastes space that active requests could use; discarding every cache forces restoration or repeated prefill when sessions resume. These intervals differ with the task: the same shell tool may perform a short status query or a repository-wide build. The system must therefore accommodate many long-lived caches while deciding which ones need fast access next, rather than optimizing the lifetime of a single request in isolation.

\subsection{Hierarchical Cache}

Hierarchical KV caching extends cache capacity beyond HBM with host DRAM and, optionally, slower storage~\citep{gao2024costefficientlargelanguagemodel,qin2025mooncakekvcachecentricdisaggregatedarchitecture,liu2025lmcacheefficientkvcache,318383}. It allows inactive session prefixes to remain reusable without keeping all of them on the GPU. An HBM-resident prefix can be reused directly; an externally resident prefix must be restored before computation can reuse it. Capacity expansion thus introduces a scheduling problem: which caches should occupy HBM, and when should state move between tiers?

Figure~\ref{fig:kv-scheduling-problem} illustrates two coupled decisions. \textbf{Offloading} releases HBM occupied by a selected inactive cache while preserving it in an external tier. Executing this prematurely risks a cold cache miss upon an early return, whereas delaying it impedes the reclamation of vital memory space. \textbf{Prefetching} brings external state back before the next request: late prefetch leaves transfer latency exposed, while early prefetch occupies HBM that other sessions could use. Because all sessions share a finite cache budget, a movement changes the choices available for subsequent requests. Agentic KV scheduling must balance this ongoing rotation using both expected reuse times and current memory and transfer costs.

\subsection{Existing Methods}

\input{figures/fig3_semantic_motivation.tex}

Existing cache schedulers estimate future reuse from runtime-visible signals such as recency, request history, cache size, tool identity, observed tool duration, and queue state~\citep{zheng2024sglangefficientexecutionstructured,li2026continuumefficientrobustmultiturn,pan2025kvflowefficientprefixcaching,zheng2026efficientservingdynamicagent}. These signals are causal, inexpensive, and broadly available, making them strong baselines. However, they group together operations that look identical to the runtime but represent different tasks. As illustrated in Figure~\ref{fig:semantic-motivation}, the same shell tool can issue a fast status check, a selected test, a background launch, or a long compilation; the same retrieval tool can perform either a narrow lookup or a broad scan.

The model issuing the tool call already understands much of this distinction: the immediate intent, target scope, execution mode, and current task stage. The inference runtime does not observe these semantics. Our key observation is not that the model can predict an exact completion time, but that its semantic view can reduce ambiguity in runtime cohorts. 
MIA surfaces this semantic knowledge as probabilistic advice, empowering the inference system to make highly informed, final resource allocation decisions.

\FloatBarrier
\input{method}

\input{evaluation}

\section{Related Work}

\paragraph{KV-cache memory and placement.}
PagedAttention and SGLang improve GPU cache reuse~\citep{kwon2023efficientmemorymanagementlarge,zheng2024sglangefficientexecutionstructured}; CachedAttention, Mooncake, LMCache, and Strata extend caching across memory tiers~\citep{gao2024costefficientlargelanguagemodel,qin2025mooncakekvcachecentricdisaggregatedarchitecture,liu2025lmcacheefficientkvcache,318383}, while Preble balances locality and load~\citep{srivatsa2024prebleefficientdistributedprompt}. MIA complements these mechanisms with task-specific scheduling evidence.

\paragraph{Agent-aware KV scheduling.}
Agentix and ThunderAgent schedule agent programs~\citep{316108,kang2026thunderagentsimplefastprogramaware}. Continuum predicts tool return times, KVFlow exploits workflow graphs, and PBKV predicts workflow reuse~\citep{li2026continuumefficientrobustmultiturn,pan2025kvflowefficientprefixcaching,zheng2026efficientservingdynamicagent}. MIA instead elicits interpretable task semantics and calibrates them with observed tool behavior.

\paragraph{Cross-layer and model-generated hints.}
SYMPHONY, Sutradhara, and Pie expose cross-layer coordination or programmable cache control~\citep{316572,biswas2026sutradharaintelligentorchestratorenginecodesign,gim2025pieprogrammableservingemerging}. ToolCaching and SelfBudgeter use model-generated metadata or budgets~\citep{zhai2026toolcachingefficientcachingllm,li2026selfbudgeteradaptivetokenallocation}. MIA applies semantic advice to KV scheduling while retaining resource control in the runtime.

\section{Conclusion}

We designed and implemented MIA for agentic KV-cache management. MIA combines structured semantic Hints with tool statistics and calibrates return predictions online. The runtime uses these predictions and resource costs to guide offloading and prefetching. Our evaluations show reductions in both time to first token and job completion time.

\subsection*{AI Use Statement}

We used generative AI tools to assist with writing and polishing, translation, drafting sections of the paper, and retrieving and discovering related work. We also used them for research ideation and execution, including discussing method formulations, providing feedback on experimental design, assisting with code and plotting scripts, and interpreting results. AI-generated drafts and suggestions were revised through author review, and bibliographic entries were checked against original publication sources. The authors remain responsible for the final text, claims, experimental evidence, and artifacts, including all AI-assisted content.

\subsection*{Reproducibility Statement}

The main paper describes the Hint protocol, return-time estimator, scheduling approach, and evaluation metrics. Appendix~\ref{app:implementation} details the replay procedure, Hint acquisition and cost accounting, and calibration and resource settings. Appendix~\ref{app:additional-results} provides supplementary measurements, example request traces, and the complete Terminal40 latency table, together with the scope and conditions of the comparisons.

\bibliography{iclr2027_conference}
\bibliographystyle{iclr2027_conference}

\appendix

\section{Implementation and Reproducibility}
\label{app:implementation}

\paragraph{Replay and measurement.}
The replay preserves recorded business outputs through forced decoding and executes tool-wait intervals at their original durations. Jobs follow fixed Poisson arrival schedules generated with seed 20260905; successive tool rounds are not independently rate-limited. Paired methods use the same session ordering and arrival offsets. The client imposes no additional active-job gate, while the engine admits up to 64 sequences. Measurement follows warmup and cache reset. TTFT is measured at the business-request boundary, and JCT starts at the scheduled job arrival, including queueing and tool waits. Completion checks verify the expected jobs and requests and the recorded output sequence, rather than treating a successful server exit as a complete run.

\paragraph{Hint generation and cost.}
The deployed model also generates Hints, using a same-server auxiliary request to fit the existing inference interface. This request sees only the current tool names and arguments, not future tool results. The prompt asks for call-ordered groups of operation, scope, completion mode, and a short description, plus one soft return window for the entire batch. It distinguishes executed commands from quoted text and foreground completion from a background launch; a timeout is not treated as the expected duration. JSON-schema-constrained decoding uses temperature zero. Tool-argument input is limited to 2,048 tokens, preserving the first 1,536 and last 512 when necessary; this limit does not truncate business prompts. The output budget starts at 192 tokens and increases for larger batches. Acquisition begins only if the tool is still running after three seconds, with at most one auxiliary request in flight. The statistical prior is available while the Hint is pending. Auxiliary work shares the service's compute and cache resources and is included in end-to-end measurements, including submitted work later abandoned by the client.

\paragraph{Calibration and scheduling controls.}
Calibration starts from a fixed historical prior and incorporates only completed, received tool observations. A batch supplies one observed wait for all its calls; its duration is not duplicated into artificial subtask observations. Descriptions are retained as metadata rather than parsed into scheduling commands, and confidence is a calibration-group label rather than a probability. The residual estimator adds a 1\% exponential tail to retain support beyond observed waits. The evaluated controller uses a 15-second decision horizon, a 5-millisecond minimum predicted benefit, and a 10-millisecond decision-computation budget. Prefetch planning uses the median return-time quantile and rechecks live cache state before admission. These settings distinguish the forecast from the runtime's final resource decision.

\paragraph{Resource and ablation controls.}
The A100 main configurations allocate 768 KV blocks for 9B and 320 for 35B-A3B, with 128 GiB Mooncake stores and 512 MiB staging per rank; the RTX 4090 vLLM--MIA comparison uses a 64 GiB store. Capacity sweeps vary the KV-block quota rather than assuming that equal block counts imply equal bytes across models. Ablations retain the core backend and selectively remove tool-conditioned history, semantic Hints, or online calibration. The frozen-calibration variant starts from the same fitted prior but does not update the semantic predictor; independent transfer-cost profiling remains enabled. The five-run stability experiment resets service, cache, and prior state between runs while keeping the input and arrival schedule fixed. These repeats measure service-run variability, not sensitivity to different arrival seeds.

\section{Additional Results}
\label{app:additional-results}

\input{experiment_appendix}

\end{document}

%% file: math_commands.tex
\usepackage{amsmath,amsfonts,bm}

\def\eqref#1{equation~\ref{#1}}

\def\1{\bm{1}}

\DeclareMathAlphabet{\mathsfit}{\encodingdefault}{\sfdefault}{m}{sl}
\SetMathAlphabet{\mathsfit}{bold}{\encodingdefault}{\sfdefault}{bx}{n}



%% file: figures/fig1_kv_scheduling.tex
\begin{figure}[t]
  \centering
  \includegraphics[width=\linewidth]{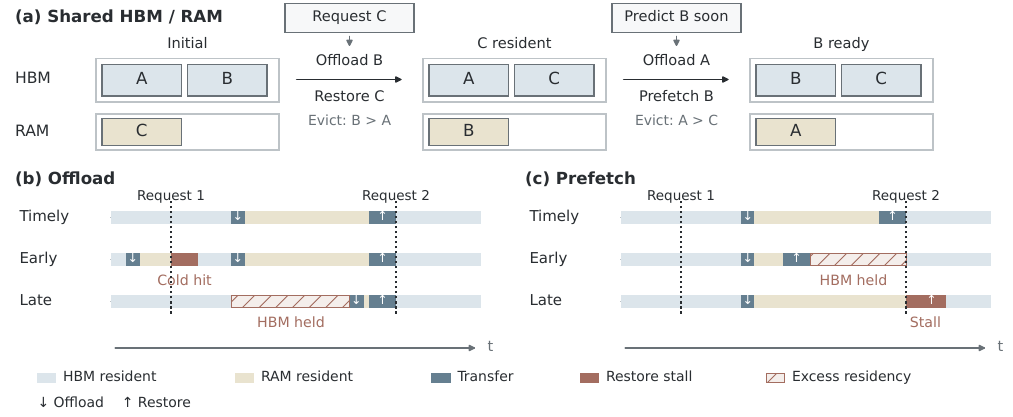}
  \caption{Hierarchical KV scheduling. (a) Requests and predicted returns trigger
  cache rotation according to eviction priority.
  (b,c) With identical request arrivals, offload and prefetch timing trade HBM
  occupancy against exposed restore latency.}
  \label{fig:kv-scheduling-problem}
\end{figure}

%% file: figures/fig2_advisor_comparison.tex
\begin{figure}[t]
  \centering
  \includegraphics[width=\linewidth]{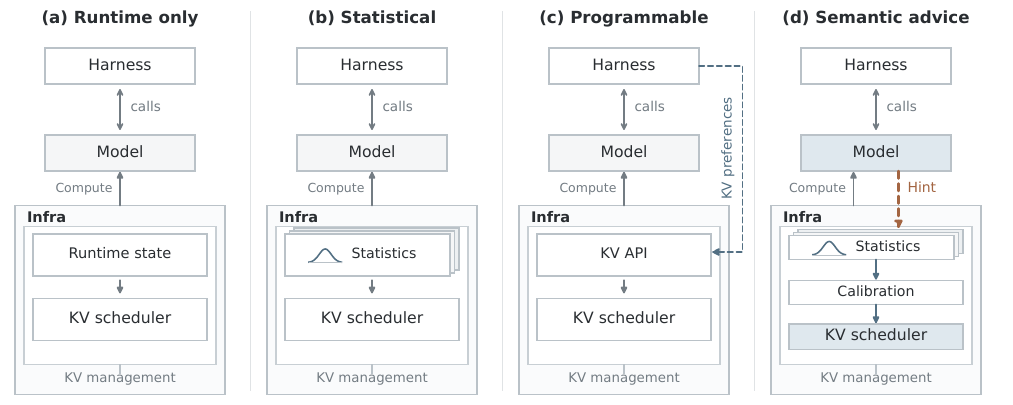}
  \caption{Information paths for KV scheduling. (a) Runtime policies use local
  state. (b) The inference runtime collects tool statistics to estimate return times.
  (c) Programmable KV interfaces accept application-defined KV preferences.
  (d) MIA supplies model-generated semantic advice; the runtime combines it with
  statistics and calibration and retains cache control.}
  \label{fig:advisor-comparison}
\end{figure}

%% file: figures/fig3_semantic_motivation.tex
\begin{wrapfigure}{R}{0.50\textwidth}
  \vspace{-8pt}
  \centering
  \includegraphics[width=\linewidth]{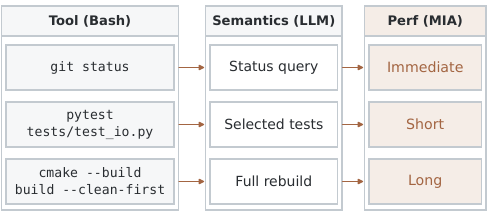}
  \caption{Calls to the same tool can exhibit different performance characteristics
  because of their task semantics. MIA maps LLM-generated semantics to scheduling features.}
  \label{fig:semantic-motivation}
  \label{fig:motivation}
  \vspace{-8pt}
\end{wrapfigure}

%% file: method.tex
\section{Method}
\label{sec:method}

MIA turns task semantics into evidence for KV-cache scheduling, rather than asking the model to control memory directly. Figure~\ref{fig:method} separates model-side Hint generation from runtime-side estimation and scheduling. The key link is a calibrated return-time distribution: it combines the model's interpretation of the current work with observed tool behavior, while leaving resource costs and physical actions to the inference engine.

\input{figures/fig4_mia_method}

\subsection{Problem Formulation}

Consider a session $i$ waiting for its current tool call or batch of calls. Let $T_i$ be the total time from dispatch until all calls in that batch return, and $a_i$ the elapsed wait. The scheduler estimates the remaining wait $R_i=T_i-a_i$, conditioned on the calls not yet having returned. All time quantities are measured in seconds, and the estimate is constructed anew for each tool-wait interval. MIA combines tool history and a semantic Hint to estimate return behavior, then uses the estimate together with memory pressure, reusable KV state, and restoration costs to guide cache movement.

\subsection{Model-Generated Semantic Hints}

\paragraph{Describe work in performance view.}
A tool name alone conflates operations with different return behavior. For example, a Bash invocation may inspect a file, run selected tests, or launch a background build. MIA describes each current call through operation, scope, and completion mode, together with a short description and a soft time window $[l_i,u_i]$; Table~\ref{tab:hint-fields} summarizes the fields used by the runtime. Scope distinguishes one target from a subset or the whole workload; mode distinguishes waiting for completion from returning a background handle. These facets let the model express why two calls to the same tool may take different amounts of time. The window summarizes plausible return times in seconds, allowing the model to convey information with credible temporal bounds, such as timeout limits.

\begin{table}[htbp]
\caption{Semantic Hint content and usage in MIA.}
\label{tab:hint-fields}
\centering\small\setlength{\tabcolsep}{5pt}
\begin{tabular}{lll}\toprule
Field & Example & Runtime use \\
\midrule
Operation / scope / mode & test / subset / sync & Select residual calibration group \\
Soft window & $[1,30]$ seconds & Set the current prediction scale \\
Confidence & low or high & Label a calibration group \\
\bottomrule\end{tabular}
\end{table}

\paragraph{Constrained invocation-specific generation.}
MIA combines prompting with constrained generation to guide the same model to produce a structured semantic Hint after generating a tool call. The prompt elicits performance-relevant semantics about the intended work, while a grammar-constrained schema specifies the Hint's output structure and allowable field values. This design captures rich task semantics while preserving the inference engine's standard autoregressive decoding process.

\subsection{Semantics-Aware Return-Time Estimation}

\paragraph{Constructing the statistical prior.}
MIA first constructs a statistical prior from completed tool waits. It combines the weighted empirical distribution of all observed waits with that of calls sharing the current tool-name combination. For a single call, this combination is its tool name; for a batch, it comprises the names of its constituent calls. The tool-specific distribution receives more weight as its observation count increases, while sparse or unseen combinations rely more on global history. We denote the resulting prior CDF by $B_i(t)$, which estimates the probability that the total wait $T_i$ is at most $t$ seconds.

\paragraph{Calibrating semantic windows.}
The numerical contribution of a Hint is its soft window $[l_i,u_i]$, whose endpoints describe plausible lower and upper bounds on the total wait from dispatch, not the remaining wait from the current instant. MIA interprets this window through historical prediction errors. For a completed historical invocation or batch $j$, let $T_j$ be its observed total wait and $[l_j,u_j]$ its associated Hint window. We transform both endpoints using $\log(1+t)$, take their midpoint as the center $\mu_j$, and use their half-width, bounded below by a positive constant, as the scale $\sigma_j$. The normalized residual is
\begin{equation}
z_j=\frac{\log(1+T_j)-\mu_j}{\sigma_j}.
\label{eq:hint-residual}
\end{equation}
Here $\sigma_j$ is a window-derived scale. Its positive lower bound prevents narrow windows from amplifying small errors. Positive residuals indicate returns later than the window center predicts, while negative residuals indicate earlier returns. The log scale accommodates waits spanning different orders of magnitude. Observed durations need not fall within their Hint windows.

Residual history is pooled globally, by tool combination, and by a semantic group that additionally includes the associated operation/scope/mode tuples and confidence label. Groups with fewer observations borrow more evidence from broader groups. For the current session $i$, MIA maps this pooled residual distribution back to durations using the current window's center $\mu_i$ and scale $\sigma_i$, defined in the same way as for historical calls. A residual $z$ maps to $\max\{0,\exp(\mu_i+\sigma_i z)-1\}$ seconds. The resulting CDF $S_i(t)$ is the semantic forecast, where the Hint supplies the current time scale and selects relevant error history and observations supply empirical probabilities. MIA then combines it with the statistical prior:
\begin{equation}
D_i(t)=(1-\lambda_i)B_i(t)+\lambda_i S_i(t),\qquad t\geq0.
\label{eq:hint-fusion}
\end{equation}
Here $D_i(t)$ is the fused total-wait CDF, and $\lambda_i\in[0,1]$ is a bounded mixture weight that increases with the amount of available residual history. Without a valid window or residual history, MIA uses $B_i$ alone. A small exponential tail is mixed into $D_i$ to obtain the final total-wait CDF $\widehat F_i$, preserving support beyond previously observed durations. Soft windows do not truncate this distribution.

\paragraph{Online correction and remaining time.}
For each group, calibration combines initial historical observations with a bounded buffer of newly completed waits, weighting recent observations more heavily and increasing their contribution as evidence accumulates. A completed call or batch updates tool history and, when its Hint is available, the corresponding residual groups. The Prediction error feedback in Figure~\ref{fig:method} denotes these updates.

The calibrated distribution $\widehat F_i$ describes the total wait from tool dispatch, whereas scheduling decisions depend on how soon the tool will return from the current instant. If session $i$ has already waited $a_i$ seconds without a return, we condition this distribution on $T_i>a_i$. The probability of returning within the next $r$ seconds is therefore, for $r\geq0$ and $\widehat F_i(a_i)<1$,
\begin{equation}
G_i(r\mid a_i)=\frac{\widehat F_i(a_i+r)-\widehat F_i(a_i)}{1-\widehat F_i(a_i)}.
\label{eq:remaining-return}
\end{equation}
The numerator removes probability mass assigned to returns before the current time, and the denominator renormalizes the remaining mass. Thus, the same Hint can support a different decision as the wait grows, without requiring a new Hint or a completed observation. If the surviving probability mass is too small for reliable numerical conditioning, the forecast is not used to override native scheduling.

\subsection{Distribution-Guided KV Scheduling}

The return distribution above is scheduling advice. As Figure~\ref{fig:method} shows, the runtime combines predicted reuse with HBM usage, current KV residency, and measured restoration costs. The aim is to make room for active requests while retaining or restoring caches whose near-term reuse would otherwise incur substantial delay. Since sessions compete for HBM, a movement must be evaluated together with its effects on other sessions rather than in isolation.

\paragraph{Offloading under competition.}
When allocation requires space, MIA compares feasible eviction choices with the native policy. It favors choices that release HBM while imposing less expected restoration delay across affected sessions, taking both return timing and the amount of reusable KV state into account. For example, a cache predicted to be reused later can be a better victim than one likely to return soon, but timing alone is insufficient when their restoration costs differ. MIA changes the native choice only when the predicted benefit justifies the additional harm to other sessions and the action passes runtime safety checks; otherwise, it retains the native policy.

\paragraph{Prefetch timing and admission.}
A return-time quantile and the estimated transfer time determine when to reconsider restoring an external cache. At that point, the runtime checks whether the cache is still missing and whether restoring it early is likely to reduce delay enough to justify displacing other caches. Prefetching too early can waste HBM or cause the imported cache to be evicted before use, while prefetching too late leaves restoration on the request's critical path. MIA therefore rechecks current residency and memory pressure before issuing a transfer, and skips imports that are already unnecessary or insufficiently beneficial. Tool completions update the histories used for subsequent predictions, closing the scheduling loop.

%% file: figures/fig4_mia_method.tex
\begin{figure}[t]
  \centering
  \includegraphics[width=\linewidth]{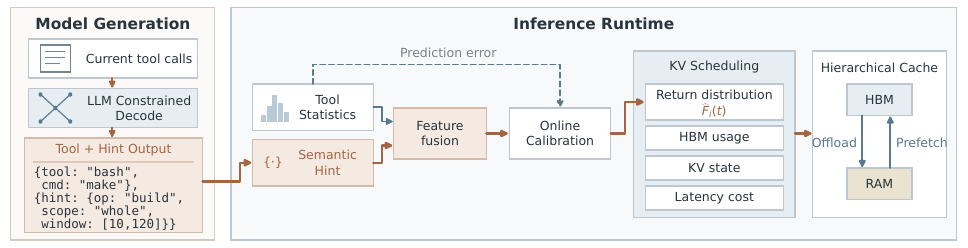}
  \caption{MIA spans model generation and inference runtime. The model provides
  semantic hints; the engine fuses them with tool statistics and online calibration
  to estimate return behavior and schedule hierarchical KV-cache movement.}
  \label{fig:method}
\end{figure}

%% file: evaluation.tex
\section{Evaluation}
\label{sec:evaluation}

We evaluate latency across job arrival rates, latency quantiles, ablations, and performance profiles using 40 Terminal-Bench traces with complete replay information. We additionally conduct a long-horizon test using 28 Trace Commons traces with longer jobs and tool waits. Supplementary stability, throughput, and cache-capacity experiments are reported in Appendix~\ref{app:additional-results}.

\subsection{Setup}

We construct Terminal40 from 40 non-image Terminal-Bench traces with complete replay information, containing 1,895 business requests~\citep{merrill2026terminalbenchbenchmarkingagentshard}. This is our primary workload for the load sweep, quantile analysis, ablations, performance profiles, and supplementary experiments. For the long-horizon test, we use Common28, comprising 28 Trace Commons traces with 4,354 business requests and 4,020 tool rounds. These traces contain longer jobs and tool waits, complementing the Terminal40 load sweep (Section~\ref{sec:long-horizon}). Both workloads are replayed with recorded business outputs preserved through forced decoding and original tool waits retained, allowing us to evaluate serving performance independently of autonomous task-solving quality.

The deployments are single-GPU Qwen3.5-9B on A100, Qwen3.5-35B-A3B on A100, and Qwen3.5-9B on RTX 4090. We compare vLLM, Continuum~\citep{li2026continuumefficientrobustmultiturn}, and MIA. Throughout the paper, vLLM denotes the baseline using Mooncake-backed hierarchical KV caching with minimal restoration-correctness adaptations, rather than an L1-only configuration. Since an open-source implementation of Continuum was unavailable for our evaluation, we reproduce it based on the paper. MIA auxiliary inference shares the business service and is included in end-to-end cost.

We vary the job arrival rate, measured in jobs per second (JPS), to evaluate each method under different load intensities. TTFT measures business-request start to first token; JCT measures scheduled job arrival to completion, including tool waits.

\subsection{Main Experiment}

\begin{figure}[htbp]
\centering\includegraphics[width=\linewidth]{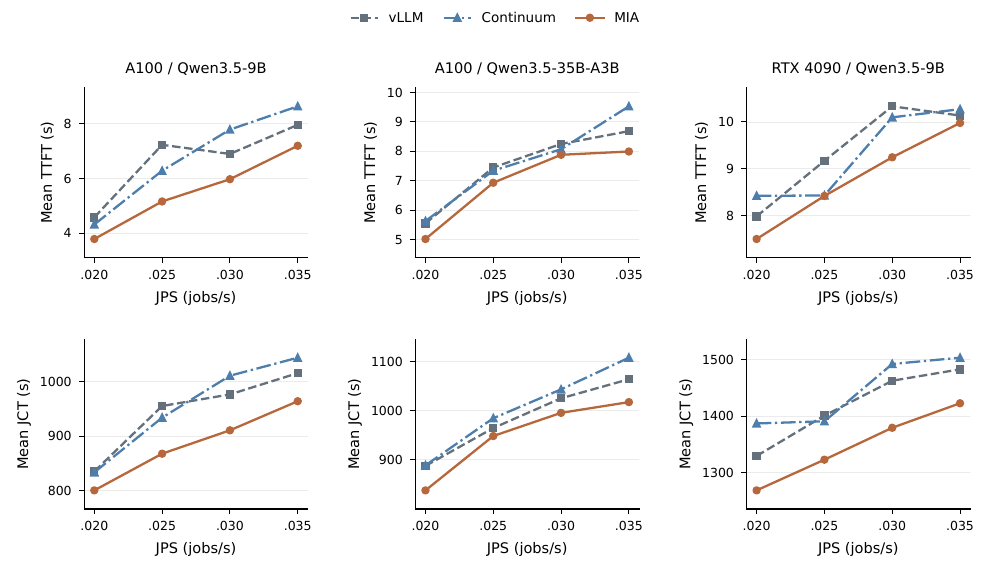}
\caption{Terminal40 performance across arrival rates. Rows show mean TTFT and JCT; columns show the three deployments.}\label{fig:main-results}
\end{figure}

Our main experiment measures serving performance on Terminal40 across JPS 0.020/0.025/0.030/0.035, as shown in Figure~\ref{fig:main-results}. Across all 12 completed vLLM--MIA pairs, mean TTFT decreases by 1.6--28.7\% and mean JCT by 1.7--9.1\%.

\subsection{Long-Horizon Test}
\label{sec:long-horizon}

\begin{figure}[htbp]
\centering\includegraphics[width=\linewidth]{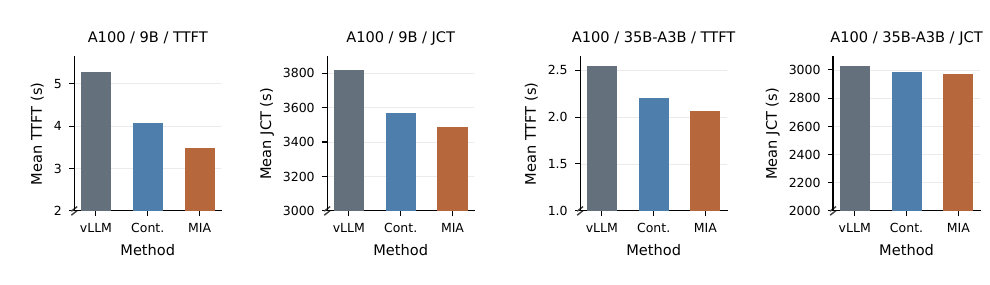}
\caption{Long-horizon test on Common28.}\label{fig:long-horizon}
\end{figure}

We use Common28 to evaluate prolonged agent sessions, retaining all tool rounds with a 200k context limit and a 160k-token sliding window. At JPS 0.002 on the two A100 deployments, MIA reduces mean TTFT by 18.8--34.0\% and mean JCT by 2.0--8.7\% relative to vLLM (Figure~\ref{fig:long-horizon}), demonstrating benefits even for jobs lasting thousands of seconds.

\subsection{Latency Quantiles}

\begin{figure}[htbp]
\centering\includegraphics[width=\linewidth]{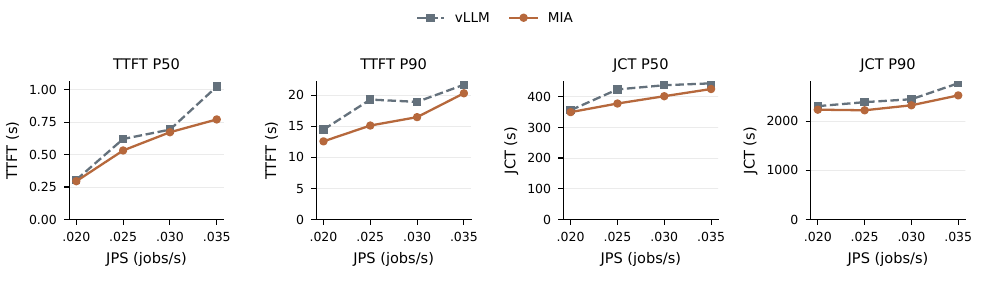}
\caption{Terminal40 latency quantiles on A100 9B.}\label{fig:quantile-design}
\end{figure}

We compare vLLM and MIA on Terminal40 with A100 9B across JPS 0.020/0.025/0.030/0.035 (Figure~\ref{fig:quantile-design}). MIA consistently lowers both P50 and P90 of TTFT and JCT across these loads, showing that the mean-latency gains extend to typical and tail requests and jobs in this setting.

\subsection{Mechanism Ablation}

Table~\ref{tab:ablation-results} evaluates the contributions of MIA's components on A100 9B / Terminal40 / JPS 0.030. Removing tool statistics disables tool-conditioned history but retains global priors; removing Hints disables semantic advice; removing calibration freezes semantic updates after the same initialization but retains transfer-cost profiling.

\input{figures/experiments/ablation_review_table}

Full MIA achieves the lowest mean TTFT and JCT. Removing Hints raises them by 6.50\% and 1.17\%; freezing calibration raises them by 4.15\% and 1.97\%. Tool-conditioned history has a smaller marginal effect (1.34\% and 0.11\%), supporting complementary but unequal contributions in this setting.

\subsection{Performance Profile}

Table~\ref{tab:profile} profiles A100 9B / Terminal40 / JPS 0.030. MIA lowers GET volume from 1,410.573 to 1,076.287 GiB and preemptions from 103 to 24, consistent with reduced restoration traffic and memory pressure. The cost includes 180,053 Hint-computation tokens and 1.555/1.202/4.030 ms mean/P50/P90 policy time.

\input{figures/experiments/profile_table}

\FloatBarrier

%% file: figures/experiments/ablation_review_table.tex
\begin{table}[t]
\centering\small\setlength{\tabcolsep}{4.5pt}
\caption{A100 9B / Terminal40 / JPS 0.030. Mean latency in seconds; $\Delta=(\mathrm{variant}/\mathrm{MIA}-1)\times100\%$, so positive values indicate higher latency.}\label{tab:ablation-results}
\begin{tabular}{lrrrr}\toprule
Variant & Mean TTFT & $\Delta$ vs. MIA & Mean JCT & $\Delta$ vs. MIA \\
\midrule
vLLM & 6.895 & +15.48\% & 976.237 & +7.21\% \\
MIA (w/o tool statistics) & 6.051 & +1.34\% & 911.594 & +0.11\% \\
MIA (w/o LLM hint) & 6.359 & +6.50\% & 921.260 & +1.17\% \\
MIA (w/o calibration) & 6.218 & +4.15\% & 928.510 & +1.97\% \\
MIA & 5.971 & +0.00\% & 910.568 & +0.00\% \\
\bottomrule\end{tabular}
\end{table}

%% file: figures/experiments/profile_table.tex
\begin{table}[t]
\centering\small\setlength{\tabcolsep}{4.5pt}
\caption{A100 9B / Terminal40 / JPS 0.030. Service-level GET time can overlap queueing and computation; it is not additive TTFT/JCT loss.}\label{tab:profile}
\begin{tabular}{lrr}\toprule
Metric & vLLM & MIA \\
\midrule
Successful GET batches & 984 & 945 \\
GET volume (GiB) & 1,410.573 & 1,076.287 \\
Cumulative GET API time (s) & 2,387.623 & 1,948.139 \\
Engine preemptions & 103 & 24 \\
Hint computed tokens & 0 & 180,053 \\
Policy mean (ms) & -- & 1.555 \\
Policy P50 (ms) & -- & 1.202 \\
Policy P90 (ms) & -- & 4.030 \\
\bottomrule\end{tabular}
\end{table}

%% file: experiment_appendix.tex
\subsection{Independent-run Stability}

We evaluate five service-reset repeats per method for vLLM and MIA on A100 9B / Terminal40 / JPS 0.030. Inputs and arrival schedules are fixed; service, KV state, and priors are reset. All five runs are retained. This tests run variability, not variability across Poisson seeds or tool-interaction rounds.

\begin{figure}[htbp]
\centering\includegraphics[width=\linewidth]{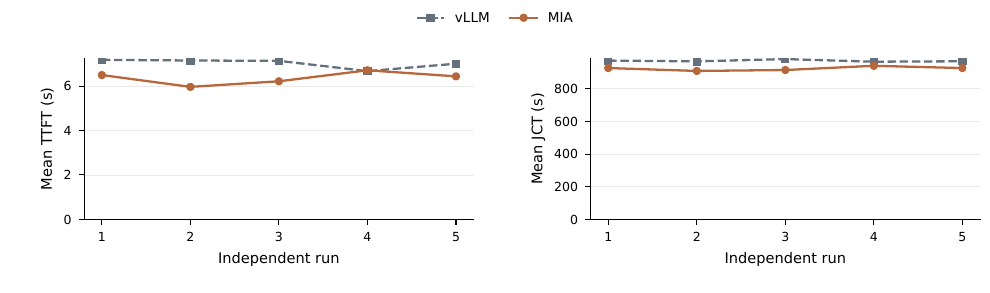}
\caption{Mean TTFT and JCT across five independent service runs, A100 9B / Terminal40 / JPS 0.030.}\label{fig:round-stability}
\end{figure}

\paragraph{Repeat protocol.}

Each repeat uses the same input and arrival schedule. Per-run records retain mean/P50/P90 TTFT and JCT for all five runs. We use independent service resets rather than request-level bootstrap samples to characterize run variability.

\subsection{Method Effectiveness}

Table~\ref{tab:mechanism} distinguishes hint production, decision participation, and physical cache operations on Terminal40 with A100 9B / JPS 0.030. Of 197 valid Hints, 170 are used by decisions, but the 588 full-policy applications are not 588 hint-only gains.

\input{figures/experiments/mechanism_table}

\begin{figure}[htbp]
\centering\includegraphics[width=.55\linewidth]{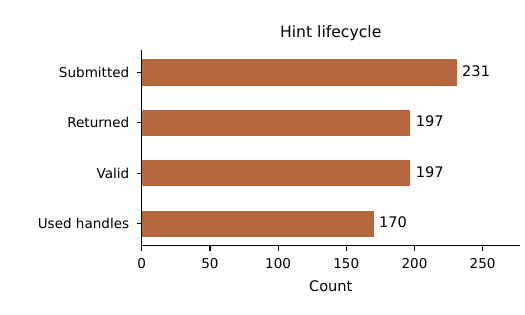}
\caption{MIA Hint lifecycle counts, A100 9B / Terminal40 / JPS 0.030.}
\label{fig:lifecycle}
\end{figure}
\begin{figure}[htbp]
\centering\includegraphics[width=\linewidth]{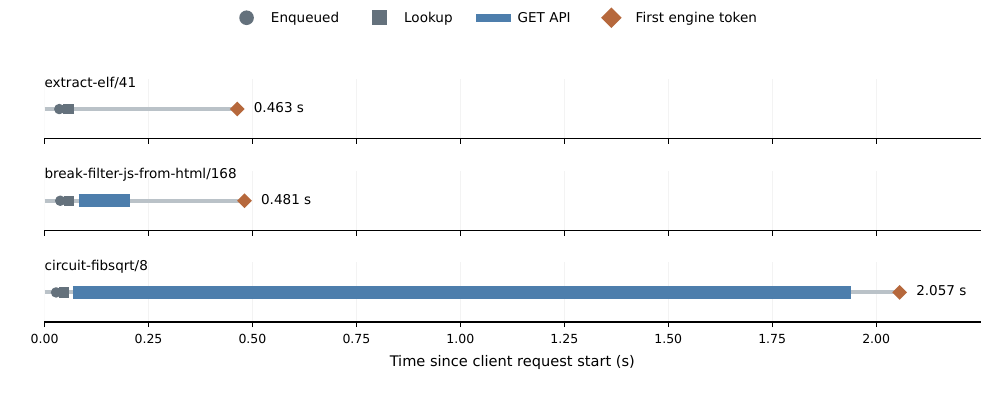}
\caption{Three observed MIA business-request event traces.}
\label{fig:request-traces}
\end{figure}
\subsection{Finite-trace Throughput}

The throughput view uses the same A100 9B / Terminal40 / JPS 0.030 scene. Output tokens per second divides business output by the measurement interval through final completion, including arrivals and drain.

\begin{figure}[htbp]
\centering\includegraphics[width=.75\linewidth]{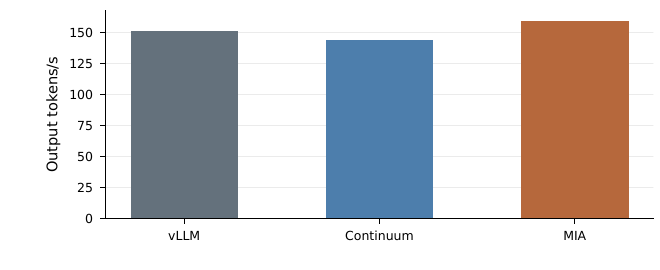}
\caption{Finite-trace business output rate at A100 9B / Terminal40 / JPS 0.030.}\label{fig:throughput-scene}
\end{figure}

\begin{figure}[htbp]
\centering\includegraphics[width=\linewidth]{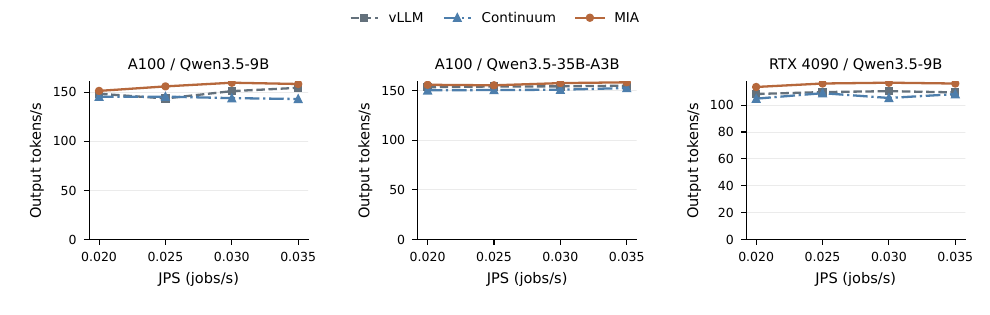}
\caption{Terminal40 business output tokens per second over the finite-trace measurement window, including arrivals and drain.}
\label{fig:throughput}
\end{figure}
\subsection{KV-capacity Sensitivity}

We vary HBM KV capacity on A100 at Terminal40 / JPS 0.030: 512, 640, 768, 1024, and 1536 blocks for 9B, and 224, 256, 320, 384, and 448 blocks for 35B-A3B. Each model uses its own block layout, so equal block counts need not represent equal memory sizes.

\begin{figure}[htbp]
\centering\includegraphics[width=\linewidth]{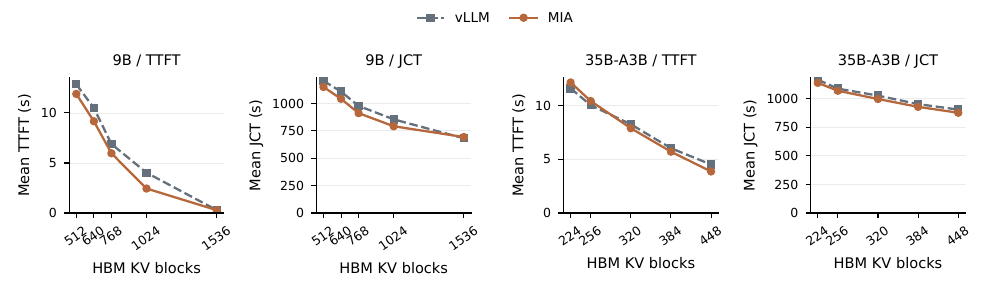}
\caption{KV-capacity sensitivity on A100 / Terminal40 / JPS 0.030: 9B (left) and 35B-A3B (right). Each model retains five measured capacities.}\label{fig:hbm-sensitivity}
\end{figure}

The curves retain regressions, including the low-capacity 35B TTFT results and the 9B JCT result at 1536 blocks.

\FloatBarrier

%% file: figures/experiments/mechanism_table.tex
\begin{table}[t]
\centering\small\setlength{\tabcolsep}{4.5pt}
\caption{MIA on A100 9B / Terminal40 / JPS 0.030. Counts have different denominators and do not establish hint-only benefit.}\label{tab:mechanism}
\begin{tabular}{lr}\toprule
Metric & Terminal40 \\
\midrule
Hint submissions & 231 \\
Hint returns & 197 \\
Valid hints & 197 \\
Handles used by decisions & 170 \\
Full-policy applications & 588 \\
Demote-order events & 588 \\
\bottomrule\end{tabular}
\end{table}

%% file: iclr2027_conference.bib
@misc{kwon2023efficientmemorymanagementlarge,
  title={Efficient Memory Management for Large Language Model Serving with PagedAttention},
  author={Woosuk Kwon and Zhuohan Li and Siyuan Zhuang and Ying Sheng and Lianmin Zheng and Cody Hao Yu and Joseph E. Gonzalez and Hao Zhang and Ion Stoica},
  year={2023},
  eprint={2309.06180},
  archivePrefix={arXiv},
  primaryClass={cs.LG},
  url={https://arxiv.org/abs/2309.06180}
}

@misc{zheng2024sglangefficientexecutionstructured,
  title={SGLang: Efficient Execution of Structured Language Model Programs},
  author={Lianmin Zheng and Liangsheng Yin and Zhiqiang Xie and Chuyue Sun and Jeff Huang and Cody Hao Yu and Shiyi Cao and Christos Kozyrakis and Ion Stoica and Joseph E. Gonzalez and Clark Barrett and Ying Sheng},
  year={2024},
  eprint={2312.07104},
  archivePrefix={arXiv},
  primaryClass={cs.AI},
  url={https://arxiv.org/abs/2312.07104}
}

@misc{gao2024costefficientlargelanguagemodel,
  title={Cost-Efficient Large Language Model Serving for Multi-turn Conversations with CachedAttention},
  author={Bin Gao and Zhuomin He and Puru Sharma and Qingxuan Kang and Djordje Jevdjic and Junbo Deng and Xingkun Yang and Zhou Yu and Pengfei Zuo},
  year={2024},
  eprint={2403.19708},
  archivePrefix={arXiv},
  primaryClass={cs.CL},
  url={https://arxiv.org/abs/2403.19708}
}

@inproceedings{qin2025mooncakekvcachecentricdisaggregatedarchitecture,
  title={Mooncake: Trading More Storage for Less Computation {\textemdash} A {KVCache-centric} Architecture for Serving {LLM} Chatbot},
  author={Ruoyu Qin and Zheming Li and Weiran He and Jialei Cui and Feng Ren and Mingxing Zhang and Yongwei Wu and Weimin Zheng and Xinran Xu},
  booktitle={23rd USENIX Conference on File and Storage Technologies (FAST 25)},
  year={2025},
  isbn={978-1-939133-45-8},
  address={Santa Clara, CA},
  pages={155--170},
  url={https://www.usenix.org/conference/fast25/presentation/qin},
  publisher={USENIX Association},
  month=feb
}

@misc{srivatsa2024prebleefficientdistributedprompt,
  title={Preble: Efficient Distributed Prompt Scheduling for LLM Serving},
  author={Vikranth Srivatsa and Zijian He and Reyna Abhyankar and Dongming Li and Yiying Zhang},
  year={2024},
  eprint={2407.00023},
  archivePrefix={arXiv},
  primaryClass={cs.DC},
  url={https://arxiv.org/abs/2407.00023}
}

@misc{li2026continuumefficientrobustmultiturn,
  title={Continuum: Efficient and Robust Multi-Turn LLM Agent Scheduling with KV Cache Time-to-Live},
  author={Hanchen Li and Runyuan He and Qiuyang Mang and Qizheng Zhang and Huanzhi Mao and Xiaokun Chen and Hangrui Zhou and Huanchen Zhang and Alvin Cheung and Joseph Gonzalez and Ion Stoica},
  year={2026},
  eprint={2511.02230},
  archivePrefix={arXiv},
  primaryClass={cs.OS},
  url={https://arxiv.org/abs/2511.02230}
}

@misc{pan2025kvflowefficientprefixcaching,
  title={KVFlow: Efficient Prefix Caching for Accelerating LLM-Based Multi-Agent Workflows},
  author={Zaifeng Pan and Ajjkumar Patel and Zhengding Hu and Yipeng Shen and Yue Guan and Wan-Lu Li and Lianhui Qin and Yida Wang and Yufei Ding},
  year={2025},
  eprint={2507.07400},
  archivePrefix={arXiv},
  primaryClass={cs.DC},
  url={https://arxiv.org/abs/2507.07400}
}

@misc{zheng2026efficientservingdynamicagent,
  title={Efficient Serving for Dynamic Agent Workflows with Prediction-based KV-Cache Management},
  author={Haoyu Zheng and Fangcheng Fu and Jia Wu and Binhang Yuan and Yongqiang Zhang and Hao Wang and Yuanyuan Zhu and Xiao Yan and Jiawei Jiang},
  year={2026},
  eprint={2605.06472},
  archivePrefix={arXiv},
  primaryClass={cs.LG},
  url={https://arxiv.org/abs/2605.06472}
}

@misc{biswas2026sutradharaintelligentorchestratorenginecodesign,
  title={Sutradhara: An Intelligent Orchestrator-Engine Co-design for Tool-based Agentic Inference},
  author={Anish Biswas and Kanishk Goel and Srivarshinee S and Jayashree Mohan and Alind Khare and Anjaly Parayil and Ramachandran Ramjee and Chetan Bansal},
  year={2026},
  eprint={2601.12967},
  archivePrefix={arXiv},
  primaryClass={cs.DC},
  url={https://arxiv.org/abs/2601.12967}
}

@misc{zhu2026tracelabcharacterizingcodingagent,
  title={TraceLab: Characterizing Coding Agent Workloads for LLM Serving},
  author={Kan Zhu and Mathew Jacob and Chenxi Ma and Yi Pan and Stephanie Wang and Arvind Krishnamurthy and Baris Kasikci},
  year={2026},
  eprint={2606.30560},
  archivePrefix={arXiv},
  primaryClass={cs.LG},
  url={https://arxiv.org/abs/2606.30560}
}

@misc{kang2026thunderagentsimplefastprogramaware,
  title={ThunderAgent: A Simple, Fast and Program-Aware Agentic Inference System},
  author={Hao Kang and Ziyang Li and Weili Xu and Xinyu Yang and Yinfang Chen and Junxiong Wang and Beidi Chen and Tushar Krishna and Chenfeng Xu and Simran Arora},
  year={2026},
  eprint={2602.13692},
  archivePrefix={arXiv},
  primaryClass={cs.OS},
  url={https://arxiv.org/abs/2602.13692}
}

@misc{gim2025pieprogrammableservingemerging,
  title={Pie: A Programmable Serving System for Emerging LLM Applications},
  author={In Gim and Zhiyao Ma and Seung-seob Lee and Lin Zhong},
  year={2025},
  eprint={2510.24051},
  archivePrefix={arXiv},
  primaryClass={cs.CL},
  doi={https://doi.org/10.1145/3731569.3764814},
  url={https://arxiv.org/abs/2510.24051}
}

@misc{zhai2026toolcachingefficientcachingllm,
  title={ToolCaching: Towards Efficient Caching for LLM Tool-calling},
  author={Yi Zhai and Dian Shen and Junzhou Luo and Bin Yang},
  year={2026},
  eprint={2601.15335},
  archivePrefix={arXiv},
  primaryClass={cs.SE},
  url={https://arxiv.org/abs/2601.15335}
}

@misc{liu2025lmcacheefficientkvcache,
  title={LMCache: An Efficient KV Cache Layer for Enterprise-Scale LLM Inference},
  author={Yuhan Liu and Yihua Cheng and Jiayi Yao and Yuwei An and Xiaokun Chen and Shaoting Feng and Yuyang Huang and Samuel Shen and Rui Zhang and Kuntai Du and Junchen Jiang},
  year={2025},
  eprint={2510.09665},
  archivePrefix={arXiv},
  primaryClass={cs.LG},
  url={https://arxiv.org/abs/2510.09665}
}

@misc{li2026selfbudgeteradaptivetokenallocation,
  title={SelfBudgeter: Adaptive Token Allocation for Efficient LLM Reasoning},
  author={Zheng Li and Qingxiu Dong and Jingyuan Ma and Di Zhang and Kai Jia and Zhifang Sui},
  year={2026},
  eprint={2505.11274},
  archivePrefix={arXiv},
  primaryClass={cs.AI},
  url={https://arxiv.org/abs/2505.11274}
}

@misc{merrill2026terminalbenchbenchmarkingagentshard,
  title={Terminal-Bench: Benchmarking Agents on Hard, Realistic Tasks in Command Line Interfaces},
  author={Mike A. Merrill and Alexander G. Shaw and Nicholas Carlini and Boxuan Li and Harsh Raj and Ivan Bercovich and Lin Shi and Jeong Yeon Shin and Thomas Walshe and E. Kelly Buchanan and Junhong Shen and Guanghao Ye and Haowei Lin and Jason Poulos and Maoyu Wang and Marianna Nezhurina and Jenia Jitsev and Di Lu and Orfeas Menis Mastromichalakis and Zhiwei Xu and Zizhao Chen and Yue Liu and Robert Zhang and Leon Liangyu Chen and Anurag Kashyap and Jan-Lucas Uslu and Jeffrey Li and Jianbo Wu and Minghao Yan and Song Bian and Vedang Sharma and Ke Sun and Steven Dillmann and Akshay Anand and Andrew Lanpouthakoun and Bardia Koopah and Changran Hu and Etash Guha and Gabriel H. S. Dreiman and Jiacheng Zhu and Karl Krauth and Li Zhong and Niklas Muennighoff and Robert Amanfu and Shangyin Tan and Shreyas Pimpalgaonkar and Tushar Aggarwal and Xiangning Lin and Xin Lan and Xuandong Zhao and Yiqing Liang and Yuanli Wang and Zilong Wang and Changzhi Zhou and David Heineman and Hange Liu and Harsh Trivedi and John Yang and Junhong Lin and Manish Shetty and Michael Yang and Nabil Omi and Negin Raoof and Shanda Li and Terry Yue Zhuo and Wuwei Lin and Yiwei Dai and Yuxin Wang and Wenhao Chai and Shang Zhou and Dariush Wahdany and Ziyu She and Jiaming Hu and Zhikang Dong and Yuxuan Zhu and Sasha Cui and Ahson Saiyed and Arinbj{"o}rn Kolbeinsson and Jesse Hu and Christopher Michael Rytting and Ryan Marten and Yixin Wang and Alex Dimakis and Andy Konwinski and Ludwig Schmidt},
  year={2026},
  eprint={2601.11868},
  archivePrefix={arXiv},
  primaryClass={cs.SE},
  url={https://arxiv.org/abs/2601.11868}
}

@inproceedings{316108,
  author={Michael Luo and Xiaoxiang Shi and Colin Cai and Tianjun Zhang and Justin Wong and Yichuan Wang and Chi Wang and Yanping Huang and Zhifeng Chen and Joseph E. Gonzalez and Ion Stoica},
  title={Agentix: An Efficient Serving Engine for {LLM} Agents as General Programs},
  booktitle={23rd USENIX Symposium on Networked Systems Design and Implementation (NSDI 26)},
  year={2026},
  isbn={978-1-939133-54-0},
  address={Renton, WA},
  pages={2443--2459},
  url={https://www.usenix.org/conference/nsdi26/presentation/luo},
  publisher={USENIX Association},
  month=may
}

@inproceedings{318383,
  author={Zhiqiang Xie and Ziyi Xu and Mark Zhao and Yuwei An and Vikram Sharma Mailthody and Scott Mahlke and Michael Garland and Christos Kozyrakis},
  title={Strata: Hierarchical Context Caching for Long Context Language Model Serving},
  booktitle={20th USENIX Symposium on Operating Systems Design and Implementation (OSDI 26)},
  year={2026},
  isbn={978-1-939133-55-7},
  address={Seattle, WA},
  pages={1--16},
  url={https://www.usenix.org/conference/osdi26/presentation/xie-zhiqiang},
  publisher={USENIX Association},
  month=jul
}

@inproceedings{316572,
  author={Saurabh Agarwal and Bodun Hu and Anyong Mao and Aditya Akella and Shivaram Venkataraman},
  title={{SYMPHONY}: Enabling {Compute-Memory} Disaggregation in {LLM} Serving Systems},
  booktitle={23rd USENIX Symposium on Networked Systems Design and Implementation (NSDI 26)},
  year={2026},
  isbn={978-1-939133-54-0},
  address={Renton, WA},
  pages={2027--2041},
  url={https://www.usenix.org/conference/nsdi26/presentation/agarwal},
  publisher={USENIX Association},
  month=may
}
